\documentclass[journal=amlccd, manuscript=letter]{achemso}
\SectionsOn 
\SectionNumbersOff

\usepackage[T1]{fontenc}
\usepackage{amsmath}
\usepackage{amssymb}
\usepackage{graphicx}
\usepackage{siunitx}
\usepackage{booktabs}

\newcommand{\Rg}{R_g} 
\newcommand{\RgInf}{R_g^{\infty}} 
\newcommand{\RgMax}{R_g^\mathrm{max}} 
\newcommand{\lp}{\ell_{\text{p}}} 
\newcommand{\Ueff}{\Phi_{\text{eff}}} 
\newcommand{\dU}{\Delta U} 
\newcommand{\dS}{\Delta S} 
\newcommand{\focc}{\phi} 
\newcommand{\kB}{k_{\text{B}}}
\newcommand{\kBT}{\ensuremath{\kB T}}

\DeclareSIUnit{\kBT}{\mathnormal{k_{\mathrm{B}}T}}
\DeclareSIUnit{\Rg}{\mathnormal{R_g}}
\DeclareSIUnit{\RgInf}{\mathnormal{R_g^{\infty}}}
\DeclareSIUnit{\RgMax}{\mathnormal{R_g^{\mathrm{max}}}}
\DeclareSIUnit{\poise}{P}
\DeclareSIUnit{\angstrom}{\text{\AA}}

\title{Architecture-Dependent Interactions and Collective Behavior of Star-Polymer-Like Brushes}

\author{Stephan Hufnagl}
\email{stephan.hufnagl@univie.ac.at}
\affiliation{Faculty of Physics, University of Vienna, Boltzmanngasse 5, 1090 Vienna, Austria}

\author{Edyta Raczy\l \l o}
\affiliation{Department of Theoretical Chemistry, Institute of Chemical Sciences, Faculty of Chemistry, Maria Curie-Sk\l odowska University in Lublin, 20-031~Lublin, Poland}

\author{Svyatoslav Kondrat}
\affiliation{Institute of Physical Chemistry, Polish Academy of Sciences, 01-224 Warsaw, Poland}
\alsoaffiliation{Institute for Computational Physics, University of Stuttgart, 70569 Stuttgart, Germany}

\author{Christos N. Likos}
\affiliation{Faculty of Physics, University of Vienna, Boltzmanngasse 5, 1090 Vienna, Austria}

\author{Andreas Z\"{o}ttl}
\email{andreas.zoettl@univie.ac.at}
\affiliation{Faculty of Physics, University of Vienna, Boltzmanngasse 5, 1090 Vienna, Austria}

\begin{document}

\raggedbottom

\begin{abstract}

Star-polymer-like brushes consist of polymer arms tethered to a common core and provide model colloids with effective interactions tunable through polymer length, density, and arm stiffness. We use Brownian dynamics simulations to investigate how the effective interactions and collective behavior depend on arm stiffness and tethering architecture. In hedgehog brushes, the bending stiffness of the arms extends to the joint with the core; in hairy ball brushes, this joint remains flexible. The radius of gyration of both architectures increases with stiffness and saturates, while hairy ball brushes remain smaller than their hedgehog counterparts. Counterintuitively, stiffer arms make the effective pair repulsion softer. This softening also affects collective behavior: increasing stiffness makes the brush assemblies more gas-like. However, for stiff arms, hairy ball brushes repel up to twice as strongly as hedgehog brushes, a feature we attribute to a larger entropic penalty upon overlap.

\end{abstract}

\maketitle

\begin{tocentry}
  \centering\vfill
  \includegraphics[width=8cm,height=4cm,keepaspectratio]{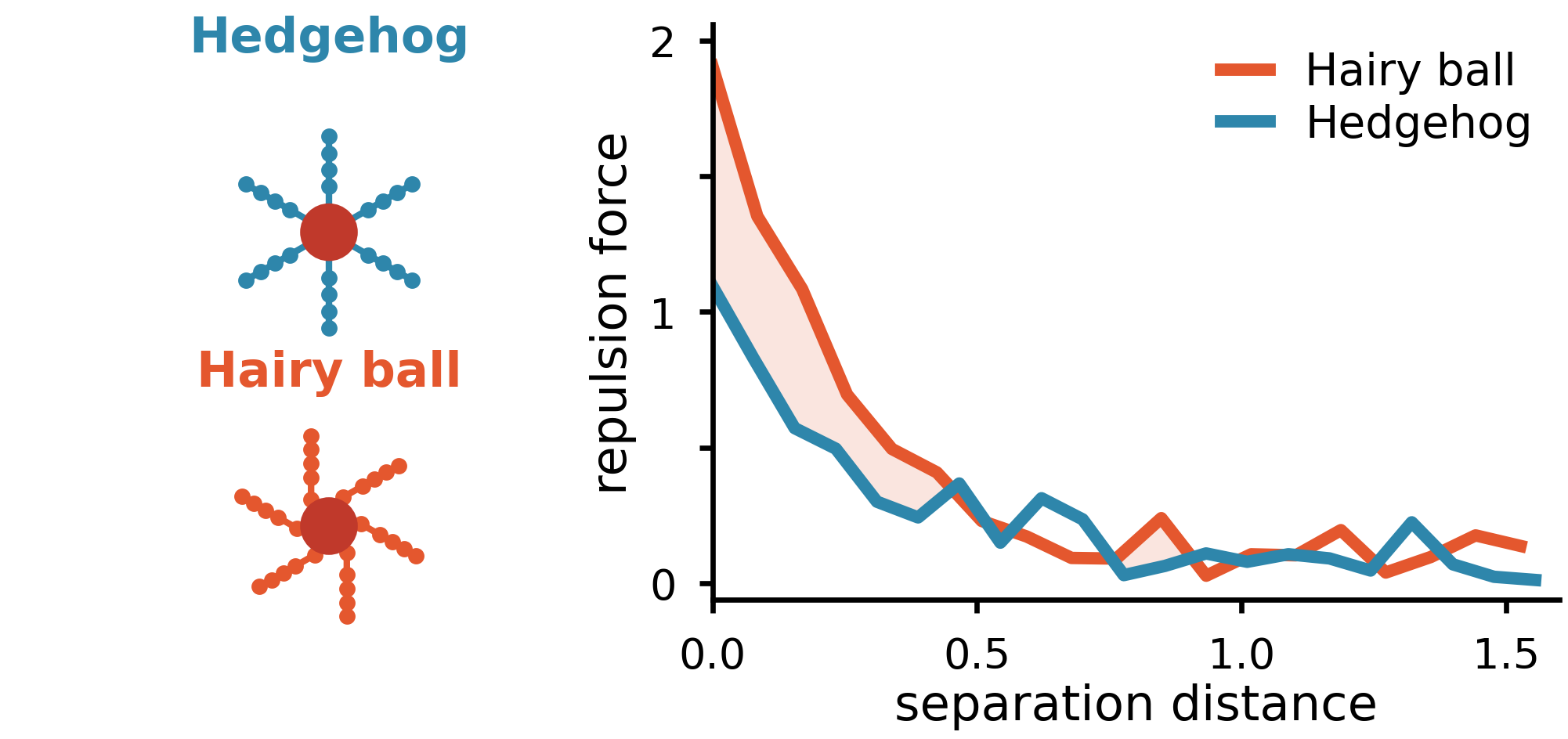}
  \vfill
\end{tocentry}

Polymer-based, soft, deformable and interpenetrable colloids belong to the most common building blocks of soft matter and tuning their softness allows us to bridge between impenetrable hard spheres and single polymer chains.\cite{vlassopoulos:cocis:2014,Likos2001} The internal structure of the soft colloids along with their properties to interpenetrate or form facets upon strong compression have a profound influence on the properties of the resulting glassy or jammed materials.\cite{vanhecke:jpcm:2009, Vlassopoulos:Cloitre:2021,menut:sm:2012,pellet:sm:2016, gury:acsnano:2025} A great deal of experimental work has been performed in analyzing the role of faceting and interpenetration in well-controlled, model cross-linked microgel particles as well as in multiarm star polymer solutions. Early work on microgels showed that polymer chain entanglement in interpenetrated regions introduces effective attractions slowing down structural relaxations,\cite{holmqvist:prl:2012} whereas in later work the interplay between interpenetration and faceting at various stages of compression has been analyzed.\cite{conley:sciadv:2017} The link between microscopic faceting and macroscopic rheology for microgel suspensions has been established in the work by Conley \textit{et al.},\cite{conley:natcomm:2019}
whereas recently Petrunin \textit{et al.}\ examined how the addition of electrostatic interactions shifts the balance between interpenetration and faceting in ionic microgels.\cite{petrunin:acsnano:2026} Alongside experiments, a considerable amount of work along similar lines has been performed by microscopic simulations, in which the role of the degree of cross-linking and of electrostatics are analyzed.\cite{bergman:natcomm:2018,rovigatti:mm:2019} Recently, it has been demonstrated that the degree of cross-linking plays a crucial role in the balance between interpenetration and faceting, as ultra-low-crosslinked microgels exhibit a complete absence of faceting.\cite{marin:pnas:2026}

Star polymers---macromolecules consisting of polymeric arms tethered to a common, usually point-like core---are prototypical ultrasoft colloids whose effective pair interaction can be tuned by varying the number and length of the arms.\cite{Likos1998,Likos2001} For flexible arms, a star polymer behaves as a soft, penetrable object, with an effective pair potential that increases only logarithmically at short separations, in contrast to the steep, nearly impenetrable repulsion between compact colloids.\cite{Likos2001,Witten1986} This ultrasoft interaction gives rise to the rich phase behavior of concentrated star-polymer and micellar solutions, including reentrant melting and glass formation.\cite{Likos2001,Yunus2025} High-functionality stars feature arm retraction and faceting upon mutual compression, a property that has motivated their modeling as effective liquid drops characterized by a dimensionless combination of compressibility, surface tension and size, the so-called dimensionless Egelstaff-Widom length.\cite{doukas:sm:2018} Low arm number stars,
on the other hand, have a high degree of mutual penetrability and thus the functionality controls not only the steepness of the interaction potential but also the degree of faceting in a dense multiarm star polymer suspension.

Arm rigidity is an additional factor to influence
the degree of interpenetration, which has received very little attention thus far. Indeed,
many natural and synthetic multi-arm colloids feature arms with intrinsic bending rigidity, ranging from virus-based multi-arm assemblies\cite{Cotte2017,Zavala2024} to charge-stiffened polyelectrolyte stars.\cite{Jusufi2001,Yunus2025} This raises the question of how arm stiffness affects the effective interaction between such colloids and their collective behavior
and how interpenetrable two stars with stiff arms
are in comparison to their flexible-arm counterparts.
Here, we address these issues using Brownian dynamics (BD) simulations of star-polymer-like spherical brushes. Unlike conventional star-polymer models, whose arms are tethered to a point-like or negligibly small core, our model features arms attached to a core of finite size. More specifically, we consider $f = 20$ arms, each consisting of $N = 20$ beads, attached to a core of diameter $5\,\sigma$, where $\sigma$ is the bead diameter. We vary the bending stiffness $\kappa$ of the arms from zero, corresponding to fully flexible arms, up to $300\,\kBT$. To a first approximation, the bending stiffness determines the persistence length as $\lp \approx \kappa\sigma/\kBT$.\cite{Faller1999,Faller2001} For an arm contour length of $\ell = 20\,\sigma$, stiffnesses in the range from $\kappa = \qtyrange{3}{300}{\kBT}$ correspond to $\ell_{\text{p}}/\ell = 0.15$ to $15$, spanning the semiflexible and stiff regimes.

\begin{figure}[htbp]
\centering
\includegraphics{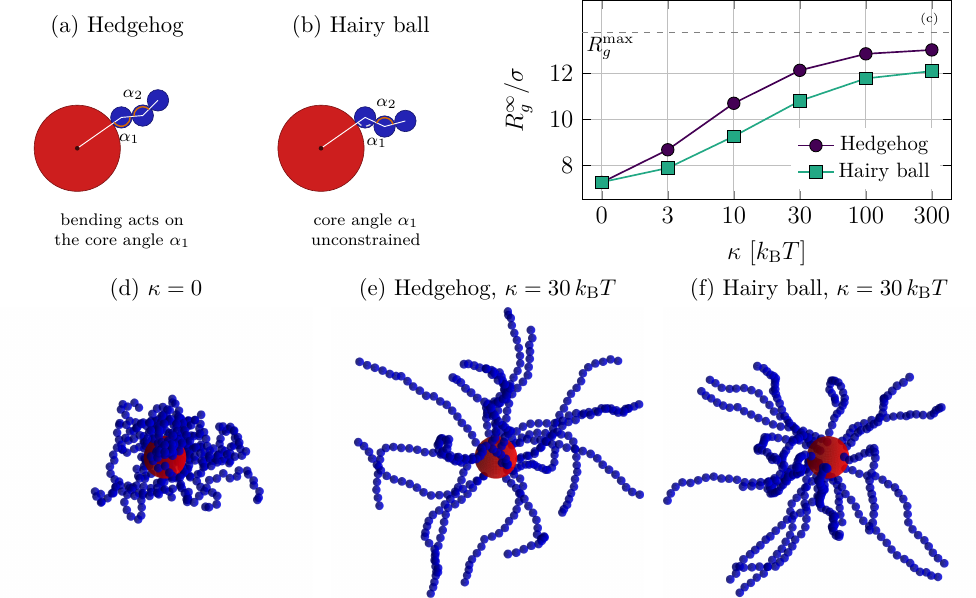}
\caption{Star-like spherical brushes and their radius of gyration. (a, b) We consider two architectures: (a) hedgehog, in which the bending potential acts on the angle $\alpha_1$ involving the core, and (b) hairy ball, in which this angle remains unconstrained and bending starts at $\alpha_2$. (c) Radius of gyration of an isolated brush, $\RgInf$, as a function of bending stiffness $\kappa$ for the hedgehog and hairy ball architectures. The six stiffness values on the horizontal axis correspond to $\lp/\ell = \SIlist{0;0.15;0.5;1.5;5;15}{}$. (d, e, f) Snapshots of a single brush for (d) $\kappa = 0$, where the two architectures coincide, and for (e) hedgehog and (f) hairy ball at $\kappa = \qty{30}{\kBT}$. In all panels,
each brush has $f = 20$ arms of $N = 20$ beads (blue) tethered to a spherical core (red)
of diameter $5\,\sigma$.}
\label{fig:setup}
\end{figure}

We also compare two architectures that differ only in where the bending potential acts: the \emph{hedgehog} configuration, in which the bending term includes the core bead, and the \emph{hairy ball} configuration, in which it acts only from the second bead of each arm onward (Figure~\ref{fig:setup}a,b). The two architectures coincide when $\kappa = 0$. Hedgehog mimics charge-stiffened polyelectrolyte stars, in which the stiffening extends to the core, whereas hairy ball mimics rigid rods, such as virus particles, grafted to a core through a flexible link. We calculate the effective pair potential from the time- and ensemble-averaged radial force between the cores of two brushes, and then use this potential in larger-scale BD simulations to investigate their collective behavior.

We first characterize isolated brushes by computing their radius of gyration, $\RgInf$ (Section~S3.2). Figure~\ref{fig:setup}c shows $\RgInf$ as a function of arm stiffness, $\kappa$, for the two architectures (hedgehog and hairy ball). In both cases, $\RgInf$ increases steeply with $\kappa$ and approaches a plateau at high stiffness. For the hedgehog architecture, $\RgInf$ at $\kappa=\qty{300}{\kBT}$ reaches approximately \qty{95}{\percent} of its maximum value, $\RgMax = \sigma \bigl[ N^{-1} \sum_{j=1}^{N} (j+2)^2 \bigr]^{1/2} \approx \qty{13.8}{\sigma}$. This value corresponds to fully stretched radial arms, in which the $j$th bead of each arm lies at a distance $(j+2)\sigma$ from the core center, so that consecutive beads are a distance $\sigma$ apart and the first bead is in contact with the core. This behavior reflects the bending potential acting at the core, which stiffens the arms along their full length and promotes their radial extension. In contrast, in the hairy ball architecture, the free joint between the core and the first bead allows the arms to fold back at their base, keeping the brush more compact even when the outer segments are stiff.

\begin{figure}[htbp]
\centering
\includegraphics{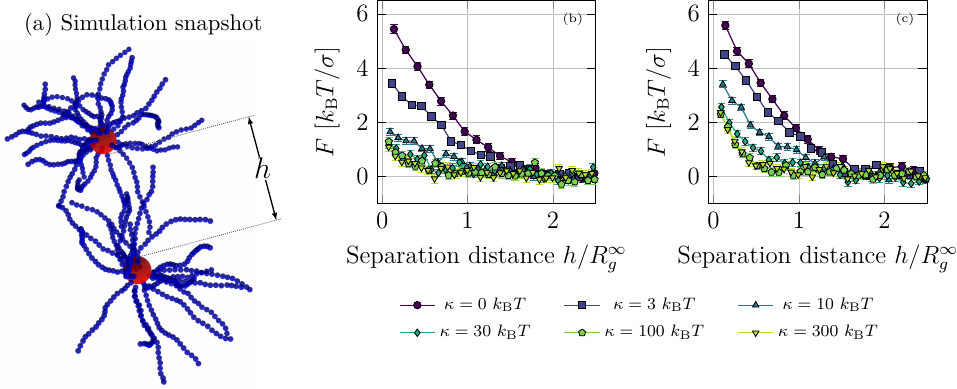}
\caption{Force between two star-like brushes. (a) Simulation snapshot of two brushes separated by a distance $h$. The snapshot shows the hedgehog architecture at $\kappa = 30\,\kBT$. (b, c) Repulsive force $F(h)$ between the brushes for (b) hedgehog and (c) hairy ball architectures at $\kappa = \SIlist{0;3;10;30;100;300}{\kBT}$ ($\ell_{\text{p}}/\ell = \SIlist{0;0.15;0.5;1.5;5;15}{}$). The force is expressed in units of $\kBT/\sigma$, and the separation in units of the radius of gyration, $\RgInf$, of the isolated brush, which depends on both architecture and stiffness (Figure~\ref{fig:setup}c). Error bars represent the standard error of the mean force over about 290 independent runs at each separation. These standard errors were also used as weights in fitting the force curves in Figure~\ref{fig:energy}. The cores do not interact directly, so $F(h)$ is the force mediated by the monomers.}
\label{fig:force}
\end{figure}

We next examine the brush size and shape as the two brushes approach each other at a separation $h$, measured between the surfaces of their cores (Figure~\ref{fig:force}a). Interestingly, neither architecture undergoes appreciable deformation. In particular, $\Rg(h)$ remains within about one percent of $\RgInf$ down to contact, while the prolateness and shape anisotropy remain small at all separations (Section~S3.2 and~Figures~S1 and~S2). This behavior likely reflects the relatively low arm density, which allows the brushes to interpenetrate rather than deform appreciably upon overlap. We therefore use $\RgInf$, which depends on the brush architecture and arm stiffness but is essentially independent of separation, as the characteristic length scale in the following analysis.

To characterize the effective interaction between two brushes, we directly compute the radial force, $F(h)$, acting on their spherical cores at a separation $h$, and obtain its time and ensemble averages. The force decreases systematically with increasing arm stiffness, $\kappa$, dropping substantially between $\kappa = 0$ and $\kappa = 30\,\kBT$ before leveling off at higher stiffnesses (Figure~\ref{fig:force}). This crossover occurs for $\kappa$ between 10 and \qty{30}{\kBT}, where the persistence length becomes comparable to the arm contour length ($\lp/\ell \sim 1$), marking the transition from flexible, ultrasoft brushes to brushes with nearly rigid arms. Above this crossover (for $\kappa = \qtyrange{30}{300}{\kBT}$, corresponding to $\lp/\ell$ varying from \numrange{1.5}{15}), the force curves cluster closely together. This regime also coincides with the saturation of $\RgInf$ (Figure~\ref{fig:setup}c). Notably, at the same positive values of $\kappa$, hairy ball brushes repel more strongly than hedgehog brushes. The difference is particularly pronounced in the near-contact region ($h \lesssim \qty{0.5}{\RgInf}$), where the force magnitudes differ by a factor of approximately 1.4 for flexible arms ($\kappa = \qty{3}{\kBT}$), with this difference roughly doubling for stiff arms ($\kappa \geq \qty{10}{\kBT}$).

\begin{figure}[htbp]
\centering
\includegraphics{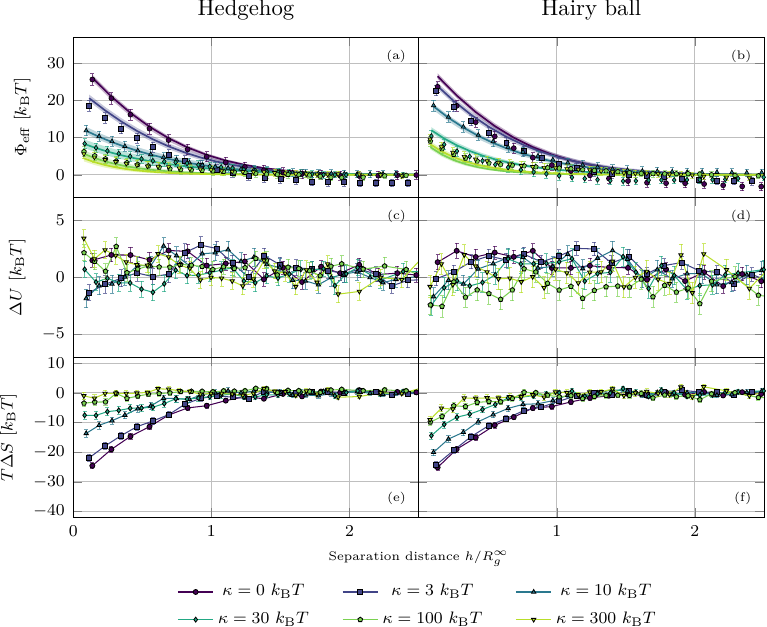}
\caption{Effective interactions and their internal-energy and entropic contributions. (a, b) Effective interaction potential $\Ueff$, (c, d) internal-energy change $\dU$, and (e, f) entropic contribution $T\dS = \dU - \Ueff$ for the hedgehog and hairy ball architectures at $\kappa = \SIlist{0;3;10;30;100;300}{\kBT}$. All quantities are measured relative to the non-interacting brushes at infinite separation. Error bars represent standard errors over independent runs. In (a, b), solid lines show the potentials obtained from fits to the measured force, and shaded bands indicate the \qty{68}{\percent} confidence intervals. Symbols show the corresponding potentials obtained by directly integrating the measured force inward from a distance of $43\,\sigma$ (Section~S3.3).}
\label{fig:energy}
\end{figure}

We next compute the effective pair potential, $\Ueff(h)$, using two approaches: numerical integration of the measured force and an independent fit of the force data to an analytical expression (Section~S3.3). The resulting potentials are presented in Figure~\ref{fig:energy}a,b, showing that hairy ball brushes exhibit stronger repulsion than hedgehog brushes (see also Figure~S3).

To elucidate the origin of these trends, we compute the change in internal energy, $\dU$, relative to infinite separation directly from the simulations. As shown in Figure~\ref{fig:energy}c,d, $\dU$ remains small for both architectures at all stiffnesses studied, with a magnitude no greater than about \qty{3.5}{\kBT}. This indicates that both the weakening of the interaction with increasing stiffness and the difference between the architectures arise predominantly from the entropic contribution, $\dS = (\dU - \Ueff)/T$, shown in Figure~\ref{fig:energy}e,f. The internal-energy contribution becomes appreciable only for the stiffest hedgehog brushes, for which $\Ueff$ itself is small. Their arms are held radially at the core and cannot bend away from an approaching brush, so at close separation the monomers of the two brushes press against each other and against the opposite core. The resulting excluded-volume energy is small per arm but adds up over all arms. Notably, $\dS < 0$, indicating that the loss of conformational entropy as the brushes approach each other contributes positively to the effective repulsion. At $\kappa = 0$, the two architectures are identical by construction and incur the same entropic penalty, $T\dS \approx \qty{25}{\kBT}$, at the smallest separation in Figure~\ref{fig:energy} ($h = \sigma$). This penalty decreases with increasing arm stiffness in both architectures, but much more rapidly for hedgehog, reaching about \qty{8}{\kBT} at $\kappa = \qty{30}{\kBT}$ and about \qty{1}{\kBT} at $\kappa = \qty{300}{\kBT}$. For hairy ball, the penalty remains larger, varying from about \qty{14}{\kBT} for $\kappa = \qty{30}{\kBT}$ to \qty{10}{\kBT} for $\kappa = \qty{300}{\kBT}$.

The decrease in the entropic penalty with increasing stiffness can be attributed to two effects: (i) stiffer arms are already more extended and therefore have less conformational freedom to lose upon overlap, and (ii) the corresponding brushes are larger (Figure~\ref{fig:setup}c), and because the number of monomers is fixed, their mean monomer density, which scales as $(\RgInf)^{-3}$, is lower, so their arms experience less restriction upon overlapping with a second brush of the same architecture. The architectural difference further explains the distinct entropy trends. In hedgehog brushes, the arms are constrained to remain more radial, whereas in hairy ball brushes, the flexible joint allows each arm to tilt at its base even when the arm itself is stiff. Overlap restricts this additional freedom, resulting in a larger entropic penalty for hairy ball brushes.

\begin{figure}[htbp]
\centering
\includegraphics{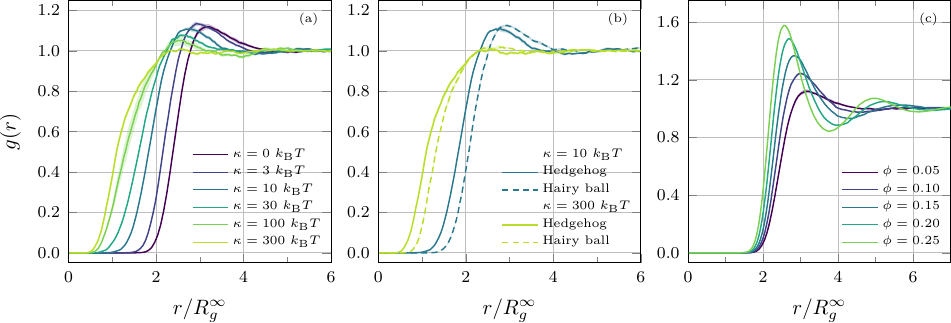}
\caption{Collective behavior of star-like brushes. (a) Radial distribution function (RDF), $g(r)$, for hedgehog brushes at $\kappa = \SIlist{0;3;10;30;100;300}{\kBT}$, obtained from multiscale BD simulations using the effective pair potential $\Ueff$ (Figure~\ref{fig:energy}). (b) Comparison of the RDFs for hedgehog and hairy ball brushes at $\kappa = \SIlist{10;300}{\kBT}$. In (a) and (b), all systems have the same brush number density, $M\sigma^3/V = \num{3.1e-5}$ ($M = 250$ brushes in a cubic box of side $200\,\sigma$), which corresponds to $\focc = 0.05$ to $0.29$ depending on architecture and stiffness. (c) Dependence of the RDF on the occupied volume fraction $\focc$ for $\kappa = 0$. Lines represent averages over five independent runs. Shaded bands show the standard errors; at most distances they are narrower than the line width.}
\label{fig:collective}
\end{figure}

We now turn to the collective behavior of these star-like brushes. Rather than simulating systems of many brushes explicitly, we reduce the computational cost using a multiscale approach: we employ the effective pair potential $\Ueff$ (Figure~\ref{fig:energy}a,b) obtained above in coarser simulations. From these simulations, we compute the radial distribution functions (RDFs), $g(r)$, of the brush centers (Figure~\ref{fig:collective}). At a fixed brush number concentration, increasing arm stiffness allows the brushes to approach each other more closely relative to their respective $\RgInf$. For example, for hedgehog brushes, $g(r) = 1/2$ is reached at $r \approx \qty{2.4}{\RgInf}$ for $\kappa = 0$, but at only $r \approx \qty{1.1}{\RgInf}$ for $\kappa = \qty{300}{\kBT}$ (Figure~\ref{fig:collective}a). At the same time, the first maximum becomes less pronounced, indicating that the stiffest brushes are nearly uncorrelated beyond the distance at which they begin to overlap. These trends reflect the weakening of the effective pair repulsion with increasing stiffness. Figure~\ref{fig:collective}b further compares hedgehog and hairy ball brushes at $\kappa = \SIlist{10;300}{\kBT}$. In units of their respective $\RgInf$, the RDFs of hairy ball brushes are shifted towards larger distances, consistent with their stronger repulsion at the same $h/\RgInf$ (Figure~S3).

Finally, Figure~\ref{fig:collective}c shows the dependence of the RDF on the brush concentration, expressed as the occupied volume fraction $\focc=4\pi M(\RgInf)^3/(3V)$, where $M$ is the number of brushes and $V$ is the simulation box volume. The results are shown for the most flexible configuration, $\kappa=0$. As $\focc$ increases, the brushes develop more pronounced liquid-like order. In particular, the first peak in $g(r)$ grows from about $1.12$ at $\focc = 0.05$ to about $1.56$ at $\focc = 0.25$, while its position shifts from $r \approx 3.2\,\RgInf$ to $r\approx 2.6\,\RgInf$. A second peak also emerges for $\focc \gtrsim 0.2$ (Figure~\ref{fig:collective}c). At still higher densities, the brushes are not expected to form cluster crystals: the Fourier transform of $\Ueff$ is non-negative for all architectures and stiffnesses, which excludes clustering according to the criterion of Likos et al.\cite{Likos2001PRE}

In conclusion, our simulations show that increasing arm stiffness stretches the arms, causing their gyration radii, $\RgInf$, to grow and eventually saturate, while weakening the effective repulsion at fixed separations, $h/\RgInf$. We attribute this weakening primarily to the reduced entropic penalty of overlap: stiffer arms have less conformational freedom to lose and are distributed over a larger brush. However, our results demonstrate that arm stiffness alone does not determine the strength of the interaction between two brushes. When the bending constraint extends to the core (hedgehog), the entropic penalty of overlap decreases substantially with increasing stiffness. In contrast, the flexible joint at the core in hairy ball brushes allows the stiff arms to tilt, keeping the brushes more compact and the entropic penalty larger. Consequently, at the same arm stiffness, hairy ball brushes exhibit a repulsion that can be roughly twice as strong as that of hedgehog brushes. Thus, the location of the bending constraint is a design variable in its own right. The weaker repulsion of stiffer brushes also shows in their collective behavior: at a fixed number density, increasing arm stiffness weakens the correlations between the brushes, so that their spatial arrangement changes from that of a weakly structured fluid to an almost uncorrelated, ideal-gas-like one, even though the stiffer brushes occupy a larger volume fraction. Both findings have implications for using star-polymer interactions to control self-assembly, glass formation, and yielding in grafted and multi-arm colloidal systems.\cite{Yunus2025}

\section{Methods}

We modeled each brush as $f = 20$ linear arms of $N = 20$ beads tethered to a spherical core. Excluded-volume interactions were modeled using a Weeks-Chandler-Andersen (WCA) potential\cite{Weeks1971} between all bead pairs and between beads and the core; for the latter, the potential is shifted outward by $2\,\sigma$, so that a bead and the core are in contact at a center distance of $3\,\sigma$, which defines the core diameter $5\,\sigma$ in the same convention as the bead diameter. Adjacent beads along each arm, as well as the first bead of each arm and the core, were connected by a finitely extensible nonlinear elastic (FENE) potential,\cite{Warner1972} following standard bead-spring polymer models.\cite{Kremer1990,Grest1990} We imposed arm stiffness through a bending potential $U_{\text{bend}} = \kappa(1-\cos\alpha)$ acting on three consecutive beads,\cite{Faller1999,Faller2001} with $\kappa = \SIlist{0;3;10;30;100;300}{\kBT}$. The two architectures differ only in whether the bending angle at the base of each arm includes the core position (hedgehog) or is left unconstrained (hairy ball); thus, the architectures coincide exactly at $\kappa = 0$.

We use Lennard-Jones reduced units, setting the thermal energy $\kBT$, bead diameter $\sigma$, and bead friction coefficient $\gamma$ to unity. The corresponding time unit is $\tau = \sigma^2\gamma/\kBT$, and the integration time step is $\Delta t = 10^{-5}\,\tau$. We propagated trajectories using the overdamped Brownian dynamics (BD) algorithm of van Gunsteren and Berendsen,\cite{Gunsteren1982,Doyle2005} in which the deterministic step uses the two most recent force evaluations.

To obtain the effective pair interaction, we held the core beads of two brushes fixed at a surface-to-surface distance $h = D - 5\,\sigma$ ($D$ being the distance between the core centers), which we decreased stepwise, allowing the system to equilibrate after each step. We accumulated the mean radial force $F(h)$ exerted on the fixed cores over $5\times10^6$ time steps and about 290 independent runs for each $h$ and $\kappa$. We then fitted the measured force to the derivative of the analytical potential $\Phi_{\text{eff}}(h) = A\,e^{-k h}\,(1 - h/h_{\text{cut}})^{s}$, namely $F(h) = -\mathrm{d}\Ueff(h)/\mathrm{d}h$, with $A$, $k$, and $s$ as free parameters for each configuration (see Table~S1 for the fitted parameters and their uncertainties). This functional form is an empirical interpolation of the force data, and no physical conclusions should be drawn from the values of its parameters. The cutoff $h_{\text{cut}} = 44\,\sigma$ represents the distance beyond which the two brushes no longer interact, so $\Ueff$ vanishes there by construction. Choosing $s \geq 2$ ensures that both $\Phi_{\text{eff}}$ and $F$ vanish continuously at the cutoff. Evaluating the fitted potential then yields $\Ueff$ in closed form, avoiding the accumulation of noise that arises from numerically integrating the force data.

We evaluated the internal-energy change $\dU(h)$ directly from the sum of the imposed WCA, FENE, and bending potentials at the same separation $h$, subtracting the energy at infinite separation. The bead--bead WCA contribution was evaluated in additional runs continued from saved production configurations, whereas all other contributions, including bead--core interactions, were taken from the production runs. The entropic contribution was then obtained as $\dS = (\dU - \Ueff)/T$. Thus, both $\dU = U(h) - U(\infty)$ and $\dS = S(h) - S(\infty)$ represent changes relative to the isolated brushes, rather than absolute quantities.

To investigate collective behavior, we employed a multiscale approach in which each star-like brush was represented as a single particle, with particles interacting via the fitted effective pair potential $\Ueff$. Each simulation contained 250 brushes in a periodic cubic box, and $g(r)$ was averaged over five independent runs. We compared all stiffnesses and both architectures at the same number density, corresponding to a box length of $200\,\sigma$. This number density gives an occupied volume fraction of $\focc = 0.05$ for $\kappa = 0$. For hedgehog brushes at $\kappa = 0$, we also varied the occupied volume fraction up to $\focc = 0.25$. See Section~S4 for details.

\section*{Supporting Information}
Model and interaction potentials, Brownian dynamics algorithm, neighbor list, simulation procedure, shape analysis, and details of the effective-potential fit with its uncertainties (PDF)

\section*{Acknowledgements}

This work was supported by the Polish National Science Centre (NCN) grant No.~2025/\allowbreak 59/\allowbreak B/\allowbreak ST3/\allowbreak 01980 to S.K.; C.N.L.~and S.K.~acknowledge CEEPUS for grant M-SI-1312-2324-180682 within the network ``Water – a common but anomalous substance that has to be taught and studied''.
The authors used Claude Code (Anthropic) during preparation of this manuscript to edit the text, to produce the TikZ source of Figure~\ref{fig:setup}a,b, and to generate plotting code. No text, data, or results were generated without author review; the authors take full responsibility for all content.

\providecommand{\latin}[1]{#1}
\makeatletter
\providecommand{\doi}
  {\begingroup\let\do\@makeother\dospecials
  \catcode`\{=1 \catcode`\}=2 \doi@aux}
\providecommand{\doi@aux}[1]{\endgroup\texttt{#1}}
\makeatother
\providecommand*\mcitethebibliography{\thebibliography}
\csname @ifundefined\endcsname{endmcitethebibliography}
  {\let\endmcitethebibliography\endthebibliography}{}

\clearpage
\section*{Supplementary Information}


\renewcommand{\thefigure}{S\arabic{figure}}
\renewcommand{\thetable}{S\arabic{table}}
\renewcommand{\theequation}{S\arabic{equation}}
\renewcommand{\thepage}{S\arabic{page}}
\renewcommand{\thesection}{S\arabic{section}}

\section{System}

The present work investigates the effective interactions between two star-like brushes using a self written simulation code based on Brownian dynamics. In this simulation, two star-like brushes are placed at distinct distances. In contrast to conventional star polymers, there is a platform (core bead) where $f = 20$ arms are linked to. The diameter of the core bead is $5\,\sigma$. Two different architectures are considered: one architecture, where the link to the core bead is flexible (hairy ball), and the other, where the link provides rigidity (hedgehog). Every arm is a chain of $N = 20$ monomers (beads). Each bead is connected to its neighboring beads in the arm using Weeks-Chandler-Andersen (WCA) and Finite Extensible Nonlinear Elastic (FENE) potentials. The first bead of each arm is also connected to the core bead using WCA and FENE. Between the beads of an arm, there is also a bending potential that acts to straighten the chain. At the connection to the core bead, this bending potential acts only in the hedgehog architecture.

\subsection{Interaction potentials}
All beads interact via the pair-wise Weeks-Chandler-Andersen (WCA) potential, the purely repulsive part of the Lennard-Jones potential, with a cutoff at $r_{\text{WCA}} = 2^{1/6}\sigma$,
\begin{equation}
\label{eq:UWCA}
    U_{\text{WCA}}\left(|\mathbf{r}_{ij}|\right) = 4\epsilon \left[ \left( \frac{\sigma}{|\mathbf{r}_{ij}|} \right)^{12} - \left( \frac{\sigma}{|\mathbf{r}_{ij}|} \right)^{6} + \frac{1}{4} \right] \Theta\left(r_{\text{WCA}} - |\mathbf{r}_{ij}|\right),
\end{equation}
which enforces excluded volume between any two beads $i \neq j$. Here $\mathbf{r}_{ij} = \mathbf{r}_j - \mathbf{r}_i$ is the relative position vector pointing from bead $i$ to bead $j$, and $\Theta$ is the Heaviside step function. The energy scale $\epsilon$ is set to the thermal energy $\kBT$, and $\sigma$ is the effective diameter of a monomer. The WCA potential acts on every pair $ij$ exactly once, including pairs of beads belonging to different brushes.

Neighboring beads $i-1$ and $i$ along an arm are connected by a finitely extensible nonlinear elastic (FENE) potential,
\begin{equation}\label{UFENE}
    U_{\text{FENE}}\left(|\mathbf{r}_{i-1,i}|\right) = -\frac{1}{2} k_{\text{bond}} R_0^2 \ln\left[1 - \left(\frac{|\mathbf{r}_{i-1,i}|}{R_0}\right)^2\right],
\end{equation}
where $R_0 = 1.5\,\sigma$ is the maximum bond extension and $k_{\text{bond}} = 30\,\kBT/\sigma^2$ the bond stiffness.

The stiffness of the arms is introduced by a bending potential on every triplet of consecutive beads $i-1$, $i$, and $i+1$,
\begin{equation}\label{Ubend}
    U_{\text{bend}}(\alpha_i) = \kappa \left(1 - \cos\alpha_i\right),
    \qquad
    \cos\alpha_i = \frac{\mathbf{r}_{i-1,i}\cdot\mathbf{r}_{i,i+1}}{|\mathbf{r}_{i-1,i}|\,|\mathbf{r}_{i,i+1}|},
\end{equation}
which is vanishes for three aligned beads. The bending stiffness takes the values $\kappa = \{0,\,3,\,10,\,30,\,100,\,300\}\,\kBT$.

Within an arm, the beads are numbered $i = 1,\dots,N$ starting at the core, whose position is denoted by $\mathbf{r}_0$, so that $\mathbf{r}_{0,j} = \mathbf{r}_j - \mathbf{r}_0$ points from the core to bead $j$. The WCA and FENE potentials with the core are evaluated at $|\mathbf{r}_{0,j}| - 2\,\sigma$, i.e. shifted outward by $2\,\sigma$, so that they keep their shape and range. A bead is therefore in contact with the core at $|\mathbf{r}_{0,j}| = 3\,\sigma$, which corresponds to a core diameter of $5\,\sigma$ in the convention in which a bead has diameter $\sigma$. Every bead $j$ of both brushes thus interacts with each core via $U_{\text{WCA}}(|\mathbf{r}_{0,j}| - 2\,\sigma)$, and the first bead of each arm is bonded to its core via $U_{\text{FENE}}(|\mathbf{r}_{0,1}| - 2\,\sigma)$.

The two configurations differ only in the first angle along each arm. The total bending energy of a brush is
\begin{equation}\label{Ubendtot}
    U_{\text{bend}}^{\text{tot}} = \sum_{\text{arms}} \sum_{i=i_0}^{N-1} \kappa \left(1 - \cos\alpha_i\right),
    \qquad
    i_0 =
    \begin{cases}
    1 & \text{hedgehog,}\\
    2 & \text{hairy ball.}
    \end{cases}
\end{equation}
In the \textit{hedgehog} configuration the angle $\alpha_1$ between the core vector $\mathbf{r}_{0,1}$ and the first bond $\mathbf{r}_{1,2}$ is included, so the bending stiffness acts directly at the core. In the \textit{hairy ball} configuration this angle is left out and the connection to the core is flexible. At $\kappa = 0$ both configurations are identical.

\section{Brownian dynamics simulations}

Brownian Dynamics is a simulation method in which the solvent is not modeled explicitly \cite{Doyle2005}. Instead of simulating individual solvent molecules, their effect is incorporated via random and frictional forces. For an overdamped system, the equation of motion for monomer $i$ is based on a simplified Langevin equation, Equation~\eqref{lagevin equation2}.

\begin{equation}
    \label{lagevin equation2}
    \frac{\mathrm{d}\mathbf{r}_i(t)}{\mathrm{d}t}=\frac{1}{\gamma}\mathbf{f}_i\{\mathbf{r}_j\}+\frac{1}{\gamma}\boldsymbol{\eta}(t)
\end{equation}

Here, $\mathbf{r}_j$ denotes the position of the $j$-th monomer, $\mathbf{f}_i$ is the total deterministic force acting on that monomer, $\gamma$ is the friction coefficient, and $\boldsymbol{\eta}_i(t)$ is a random stochastic force representing thermal fluctuations.

This equation is integrated numerically by using the algorithm developed by van Gunsteren and Berendsen~\cite{van_Gunsteren20021982}.

\begin{equation}
    \label{BG_algo}
    \mathbf{r}_i(t_n + \Delta t) = \mathbf{r}_i(t_n)
    + \frac{3\mathbf{f}_i\{\mathbf{r}_j(t_n)\}-\mathbf{f}_i\{\mathbf{r}_j(t_n-\Delta t)\}}{2\gamma}\cdot\Delta t+ \sqrt{2D\Delta t}\mathbf{W}(t_n)
\end{equation}
Here, $\Delta t$ denotes the time step of the integrator, $D$ is the diffusion coefficient of the beads and $\mathbf{W}$ is a random vector whose components are normally distributed with zero mean and unit variance. The components of $\mathbf{W}$ are uncorrelated in time. In this work, $\gamma$, $\sigma$, and $\kBT$ are set to unity (Lennard-Jones reduced units), so that $D = \kBT/\gamma = 1$ by the Einstein relation, and the time step is $\Delta t = 10^{-5}\,\tau$, where $\tau = \sigma^2\gamma/\kBT$.

\subsection{Neighbor list}\label{ch:Neighbour list}

The neighbor list includes, for each monomer, all other monomers that may come within interaction range during the next 100 time steps. The distances between each monomer and all other monomers are computed to construct this list. All monomers whose distance is less than \( 2\,\sigma \) are included in the neighbor list. The list is updated every 100 steps accordingly.

\subsection{Simulation procedure}

The numerical procedure operates in four phases: initialization, equilibration, production, and displacement. The program starts by assembling the star-like brushes, which constitutes the initialization phase.

For each simulation run, a new set of star-like brushes is generated, with the two cores placed at a surface-to-surface separation of $h = 75\,\sigma$, far outside the interaction range. To obtain a stable initial configuration, a Monte Carlo method is employed to sequentially add monomers to an arm, ensuring the energy follows the Boltzmann distribution. Since the arms are constructed sequentially, the first arm is initially not in equilibrium with the others. Consequently, the separation is reduced from $h = 75\,\sigma$ to $h = 39\,\sigma$, the outer edge of the fit range, over at least $1.8\times10^8$ steps before any data enter the analysis. All monitored observables converge within $10^8$ steps.

The equilibration is followed by a production phase of $5 \times 10^6$ steps, during which quantities such as the repulsive force, gyration tensor, and potentials are recorded. Due to rapid fluctuations, the force is averaged over blocks of 1000 steps, and the internal energy is recorded after each block, giving 5000 values of each per separation; the gyration tensor is recorded every $10^4$ steps.

The production phase is succeeded by a displacement phase. Here, one brush is shifted towards the other by a distance of $\Delta x = 0.001\,\sigma$. This displacement is followed by an equilibration period of at least $2000$ steps. These two phases are alternated $1000$ times, resulting in a total displacement of $1\,\sigma$.

\section{Analysis}
\label{sec:analysis}

\subsection{Force on the cores}\label{sec:core-force}

The force on a core follows from the interaction potentials of
Equations~\eqref{eq:UWCA} to~\eqref{Ubend} in the same way as the force $\mathbf{f}_i$ on a monomer.
For the core of brush 1, at position $\mathbf{r}_0$, the instantaneous force
$\mathbf{f}_0$ consists of the WCA repulsion of all $2Nf = 800$ monomers of both
brushes, the FENE bonds to the first beads of the arms of brush 1, and, in the
hedgehog architecture, the bending terms with the angle $\alpha_1$ of brush 1. The
total force on core 1 is its average,
\begin{equation}
    \mathbf{F}_1 = \left\langle \mathbf{f}_0 \right\rangle ,
    \label{eq:core-force}
\end{equation}
where $\langle\cdot\rangle$ denotes the average over the production phase and
over the independent runs. The cores do not interact directly, so
$\mathbf{F}_1$ is mediated entirely by the monomers. The force $F(h)$ reported
in the main text is its component along the line connecting the cores,
$F(h) = \mathbf{F}_1\cdot\hat{\mathbf{d}}$, where $\hat{\mathbf{d}}$ is the
unit vector pointing from core 2 to core 1, so that $F > 0$ means repulsion.
We checked that $\mathbf{F}_2 = -\mathbf{F}_1$ and that the component of
$\mathbf{F}_1$ perpendicular to the line connecting the cores,
$|\mathbf{F}_1\times\hat{\mathbf{d}}|$, vanishes, both within the standard
error of the mean at all separations, as required by the symmetry of the setup.

\subsection{Shape analysis}\label{sec:shape}

The gyration tensor $\mathbf{G}$ characterizes the spatial distribution of the monomers of a single brush relative to its own center of mass,
\begin{equation}
\mathbf{G}_{\alpha\beta} = \frac{1}{N_{\text{star}}} \sum_{i=1}^{N_{\text{star}}} (r_{i,\alpha} - R_{\alpha})(r_{i,\beta} - R_{\beta}),
\end{equation}
Here $r_{i,\alpha}$ denotes the $\alpha$-component of the position vector of the $i$-th monomer, and $R_{\alpha}$ the corresponding component of the center-of-mass vector, calculated from all monomer positions. The total number of beads within a single brush is $N_{\text{star}} = fN = 20 \times 20 = 400$. $\mathbf{G}$ is real and symmetric, so its eigenvalues $\lambda_1 \geq \lambda_2 \geq \lambda_3$ are real and its eigenvectors orthogonal. The shape of the brush, independent of its orientation, is therefore fully characterized by the eigenvalues.

At every sampled time step, the center of mass $\mathbf{R}$ is first computed from the instantaneous monomer positions, and $\mathbf{G}$ is then evaluated from $\mathbf{R}$ and those same positions. The shape descriptors derived from $\mathbf{G}$, namely the radius of gyration, prolateness and shape anisotropy, are likewise computed per time step from its eigenvalues; only these resulting scalars are averaged.

The squared radius of gyration $\Rg^2$ is given by the trace of the gyration tensor~\cite{schneck2024supercoiled}:
\begin{equation}\label{eq:rg}
\Rg^2 = \mathrm{Tr}(\mathbf{G}) = \lambda_1 + \lambda_2 + \lambda_3.
\end{equation}
It is a scalar quantity that characterizes the overall spatial extent of the polymer.

The Prolateness quantifies the deviation of the molecular shape from a spherical form. It is defined using the eigenvalues of the gyration tensor and can be written as ~\cite{schneck2024supercoiled}:

\begin{equation}
S = \frac{(3\lambda_1 - \Rg^2)(3\lambda_2 - \Rg^2)(3\lambda_3 - \Rg^2)}{\Rg^6}
\end{equation}

\begin{figure}[htbp]
\raggedleft
\includegraphics{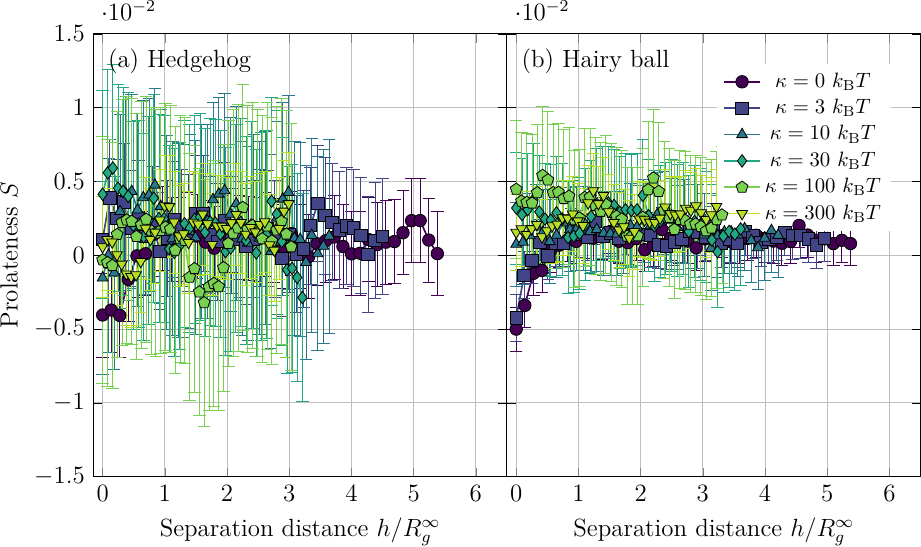}
\caption{Prolateness for the hedgehog and hairy ball architectures as a function of the surface-to-surface separation $h$, in units of the radius of gyration $\RgInf$ of the isolated brush of the same architecture and stiffness.}
\label{fig:Prolateness}
\end{figure}

The sign and magnitude of $S$ allow for classification into oblate ($S < 0$), prolate ($S > 0$), or isotropic ($S = 0$) shapes. The prolateness for different brushes is shown in Figure~\ref{fig:Prolateness}.

The Shape anisotropy quantifies the deviation between the eigenvalues of the gyration tensor and serves as a measure of the overall anisotropy of the molecular shape, independent of whether it is prolate or oblate ~\cite{schneck2024supercoiled}:

\begin{equation}
\delta = 1 - \frac{3\lambda_1\lambda_2 + 3\lambda_2\lambda_3 + 3\lambda_3\lambda_1}{\Rg^4}.
\end{equation}

\begin{figure}[htbp]
\raggedleft
\includegraphics{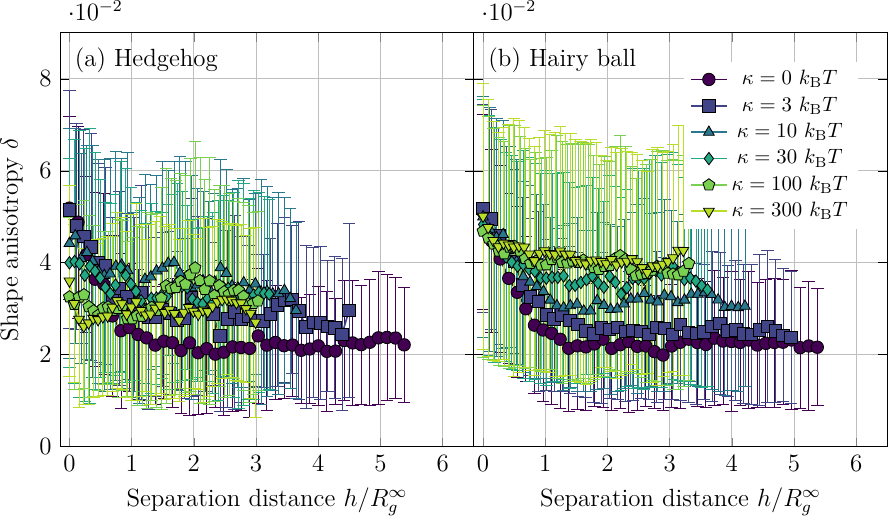}
\caption{Shape anisotropy for the hedgehog and hairy ball architectures as a function of the surface-to-surface separation $h$, in units of the radius of gyration $\RgInf$ of the isolated brush of the same architecture and stiffness.}
\label{fig:shapeansisotropie}
\end{figure}

The values lie within the range $0 \leq \delta < 1$, where $\delta = 0$ corresponds to a perfect sphere, and increasing values indicate increasing shape asymmetry. The shape anisotropy for different brushes is shown in Figure~\ref{fig:shapeansisotropie}.

\vspace{1em}

\vspace{1em}

\subsection{Determination of the effective potential}\label{sec:ueff-uncertainty}

The simulations do not measure the effective potential. They measure the mean force
$F(h)$ on the two fixed cores, and $\Phi_{\text{eff}}$ is the analytic form
\begin{equation}
    \Phi_{\text{eff}}(h) = A\,e^{-kh}\left(1-\frac{h}{h_{\text{cut}}}\right)^{s},
    \label{eq:ueff-form}
\end{equation}
with $h_{\text{cut}} = 44\,\sigma$, whose derivative $F(h) = -\mathrm{d}\Phi_{\text{eff}}(h)/\mathrm{d}h$
is fitted to the force data at $h \le 39\,\sigma$. The fit is a weighted least-squares
fit, in which each point is weighted with the standard error of $F$ over the
independent runs. The reduced $\chi^2$ lies between $0.6$ and $1.5$ for all twelve
configurations, so these errors are consistent with the scatter of the data about the
fitted curve. For five stiff configurations the data do not constrain the exponent
$s$, and it is held at its lower bound $s = 2$. The fitted parameters are listed in
Table~\ref{tab:ueff-fit}. Equation~\eqref{eq:ueff-form} is an empirical interpolation of the force data, and no physical conclusions should be drawn from the values of its parameters.

\begin{table}[htbp]
\caption{\label{tab:ueff-fit}%
Parameters of the effective-potential fit
$\Phi_{\text{eff}}(h) = A\,e^{-kh}(1-h/h_{\text{cut}})^{s}$ for all configurations.
$A$ is in units of $\kBT$, $k$ in $\sigma^{-1}$, and $s$ is dimensionless;
$h_{\text{cut}} = 44\,\sigma$ throughout. Uncertainties are one standard deviation
over the $2000$ refits of resampled force curves described in the text and are correlated
between the three parameters, so they should not be combined as if independent. An
asterisk marks the configurations for which the data do not constrain $s$ and it is
held at the continuity bound $s = 2$; there $A$ and $k$ carry the whole uncertainty.}
\begin{tabular}{cccc}
\toprule
$\kappa\,[\kBT]$ & $A$ & $k$ & $s$ \\
\midrule
\multicolumn{4}{l}{\emph{Hedgehog}}\\
$0$ & $31.8 \pm 0.9$ & $-0.525 \pm 0.120$ & $31.5 \pm 5.4$ \\
$3$ & $24.2 \pm 1.0$ & $-0.314 \pm 0.110$ & $20.7 \pm 4.8$ \\
$10$ & $13.6 \pm 1.0$ & $-0.063 \pm 0.130$ & $8.8 \pm 5.9$ \\
$30$ & $9.5 \pm 1.2$ & $0.091 \pm 0.024$ & $2^{*}$ \\
$100$ & $7.0 \pm 0.9$ & $0.178 \pm 0.039$ & $2^{*}$ \\
$300$ & $5.7 \pm 0.9$ & $0.214 \pm 0.057$ & $2^{*}$ \\
\midrule
\multicolumn{4}{l}{\emph{Hairy ball}}\\
$0$ & $32.3 \pm 0.8$ & $-0.510 \pm 0.130$ & $30.9 \pm 5.7$ \\
$3$ & $29.2 \pm 0.9$ & $-0.270 \pm 0.120$ & $19.9 \pm 5.3$ \\
$10$ & $21.9 \pm 0.9$ & $-0.060 \pm 0.088$ & $10.3 \pm 3.9$ \\
$30$ & $14.7 \pm 0.8$ & $0.083 \pm 0.082$ & $5.2 \pm 3.6$ \\
$100$ & $10.2 \pm 0.7$ & $0.269 \pm 0.027$ & $2^{*}$ \\
$300$ & $10.8 \pm 0.8$ & $0.220 \pm 0.023$ & $2^{*}$ \\
\bottomrule
\end{tabular}
\end{table}

We now turn to the statistical uncertainty of $\Phi_{\text{eff}}$. Because
$\Phi_{\text{eff}}$ is a fitted curve, its uncertainty is the uncertainty of
a fit. It is obtained by resampling the runs. For each configuration, a new set is assembled from randomly drawn runs,
in which the same run can appear more than once. The set has the same size as the
original one. The force is
averaged over this set at each separation, and the resulting mean force curve is
fitted in the same way as the original data, with the same weights and bounds. This
is repeated $2000$ times. The uncertainties in
Table~\ref{tab:ueff-fit} are the standard deviations of the parameters over the
resulting $2000$ parameter sets, and the confidence band of $\Phi_{\text{eff}}(h)$ is
the range between the 16th and the 84th percentile of the $2000$ fitted curves at
each $h$. The band stays below $1.2\,\kBT$ for every configuration.

Two choices in this procedure matter. First, whole runs are resampled, not single
data points. Each run is one continuous simulation, so its forces at different
separations are correlated. Resampling whole runs carries this correlation into the
fit. If instead each point of the mean force curve is varied independently within its
error bar, the band comes out narrower by a factor of $1.1$ to $1.9$. Second, the band is evaluated from
the fitted curves themselves and not from the parameter uncertainties. The parameters
$A$, $k$ and $s$ are strongly correlated, so their individual uncertainties are not a
good basis for the error of the curve.

The band is a statistical uncertainty and does not test the functional form of
Equation~\eqref{eq:ueff-form}, because every resampled curve is fitted with the same form.
To verify the form, $\Phi_{\text{eff}}$ is compared with the potential obtained by
direct integration of the force, described below and shown as symbols in
Figure~3a,b of the main text.

Next, we describe the potential obtained by direct integration of the force. The
symbols in Figure~3a,b of the main text show the potential obtained by
numerical integration of the measured force inward from $h = 43\,\sigma$,
\begin{equation}
    \Phi_{\text{eff}}^{\text{int}}(h) = \int_h^{43\,\sigma} F(h')\,\mathrm{d}h'.
\end{equation}
The force curve of each run is integrated separately, and the plotted value and its
error are the mean and the standard error over these integrals. The error therefore
does not rely on the forces at different separations $h$ being independent.

At large separation the brushes do not interact, and the measured force is only
statistical noise around zero. Integrating this noise inward from $h = 43\,\sigma$
adds up its fluctuations, similar to the displacement in a random walk, so the error
of $\Phi_{\text{eff}}^{\text{int}}(h)$ starts at zero and grows with the length of the integration
path. Neighboring points share almost the whole integration
path and are correlated by $0.92$ to $0.97$, so the curve is displaced as a whole and
not point by point. An offset of an entire tail is therefore a single fluctuation of
the size of the error bar and not a disagreement with the fit. Where the potential
has already decayed, this offset can even make the integrated curve negative, by up
to about $3\,\kBT$ for hairy ball at $\kappa = 0$. This offset is why the
symbols and the fitted line in Figure~3a,b of the main text do not coincide
everywhere. For $\kappa \leq 30\,\kBT$ the symbols follow the shape of the
fitted line and differ from it only by this overall shift. For $\kappa = 100$ and
$300\,\kBT$ the symbols rise more steeply towards contact than the line, by
about $1\,\kBT$, and this difference is not covered by the shaded band.

We now turn to the uncertainty of the entropic contribution
$T\Delta S = \Delta U - \Phi_{\text{eff}}$. It is obtained by
adding the uncertainties of $\Delta U$ and $\Phi_{\text{eff}}$ in quadrature, which
assumes that the two are uncorrelated. This was checked with the per-run data. For
each configuration and separation $h$, the correlation coefficient between the mean
force and the mean internal energy of the runs was computed. These coefficients have
a mean close to zero and a standard deviation of $0.06$, which is the value expected
from noise alone for about $290$ runs.

\begin{figure}[htbp]
\centering
\includegraphics{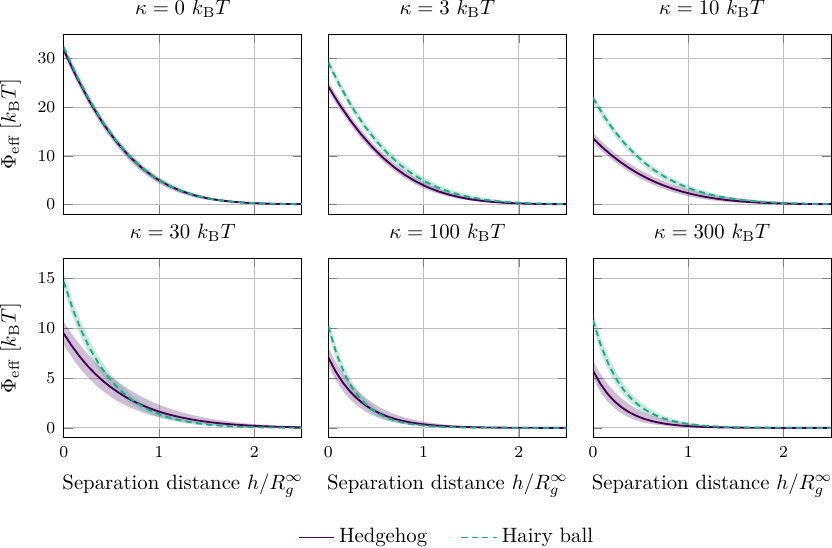}
\caption{Effective potential $\Phi_{\text{eff}}$ of the hedgehog and hairy ball
    configurations compared at each bending stiffness. Lines are the fits to the
    measured force, bands their 68\,\% confidence intervals, and the separation is
    the surface-to-surface separation in units of the isolated-brush radius of gyration of
    that architecture and stiffness. The upper and lower rows use different vertical
    scales. The two architectures are identical at $\kappa = 0$.}
\label{fig:ueff-arch-compare}
\end{figure}

Finally, we compare the effective potentials of the two architectures.
Figure~\ref{fig:ueff-arch-compare} shows hedgehog and hairy ball in the same axes, one panel per bending stiffness, using the same data as
Figure~3a,b of the main text. Lines are the fitted $\Phi_{\text{eff}}$ and shaded
areas the confidence bands described above.

At $\kappa = 0$ the two architectures are the same model. The curves coincide to
within about two percent, and this panel is a consistency check, not a comparison.
For all $\kappa > 0$ studied, the hairy ball potential is the larger of the two near
contact. At $h = 0.2\,\RgInf$ the ratio is $1.19$ at $\kappa = 3\,\kBT$,
$1.57$ at $10$, $1.39$ at $30$, $1.23$ at $100$ and $1.95$ at $300\,\kBT$,
so it is substantial at every stiffness but not monotonic in $\kappa$. At larger
separation the confidence bands of the two architectures overlap and the ordering is
no longer resolved. This happens at about $0.7$ to $0.9\,\RgInf$ for $\kappa = 3$ and
$10\,\kBT$, and at $0.1$ to $0.5\,\RgInf$ for the stiffer
configurations.

\section{Coarse-grained simulations}
\label{sec:cg_sim}

\subsection{Brownian dynamics simulations}

All simulations were performed using a customized version of the \texttt{BD\_BOX} package~\cite{dlugosz_brownian_2011}, modified to incorporate the tabulated effective pair potential. Particle trajectories were generated using the Ermak--McCammon algorithm~\cite{ermak_brownian_1978}, which updates the position $\mathbf{r}_i$ of particle $i$ over a time step $\Delta t$ according to
\begin{equation}
\mathbf{r}_i = \mathbf{r}_i^{0} + \frac{\Delta t}{\kBT} \sum_{j=1}^{M} D_{ij}^{0} \mathbf{F}_j^{0} + \mathbf{R}_i,
\end{equation}
where $M$ is the total number of particles (brushes), $\kB$ is the Boltzmann constant, and $T$ is the temperature. Here, $\mathbf{F}_j^{0}$ is the total force acting on the $j$-th particle in the initial configurations, calculated from tabulated potentials and forces provided in the input files.

The term $D_{ij}^{0}$ is a $3 \times 3$ block of the full $3M \times 3M$ diffusion tensor evaluated for the starting configuration. Although \texttt{BD\_BOX} allows hydrodynamic interactions to be included via the Rotne--Prager--Yamakawa tensor~\cite{rotne_variational_1969,yamakawa_transport_1970}, we used a diagonal diffusion tensor in our simulations, which neglects hydrodynamic interactions between particles.

Finally, $\mathbf{R}_i$ is a random displacement vector sampled from a Gaussian distribution with zero mean. Its variance is related to the diffusion tensor by:
\begin{equation}
\langle \mathbf{R}_i \mathbf{R}_j \rangle = 2 D_{ij} \Delta t, \qquad i, j = 1, \dots, M.
\end{equation}

\subsection{Simulated systems and parameters}

Particles were initially placed randomly inside a cubic simulation box of side length $L$ (varied across simulations) with periodic boundary conditions applied in all three directions. A time step of $\Delta t = \num{5.1e-6}\,\tau$ was used, and each Brownian dynamics (BD) simulation was run for at least \num{6e8} steps, corresponding to a total simulation time of at least $\num{3.1e3}\,\tau$.

{\emergencystretch=1em
Simulations were carried out for systems at a constant number density ($M\sigma^3/V = \num{3.1e-5}$) across bending stiffnesses ranging from $\kappa = 0$ to \qty{300}{\kBT} for both the hairy ball and hedgehog models, as well as for a single fixed value of $\kappa=0$ across number densities from $M\sigma^3/V = \num{3.1e-5}$ to \num{1.6e-4} for the hedgehog model. In the first case, shown in Figure~4a,b of the main text, the number of particles was fixed at $M = 250$ with a cubic box side length of $L = 200\,\sigma$.\par}

For the simulations at varying number densities, shown in Figure~4c of the main text, the number of particles was kept constant at $M = 250$ while the box side length $L$ was adjusted accordingly. The parameters of these systems are listed in Table~\ref{tab:concentrations}. Following a standard approximation, the hydrodynamic radius was set equal to the radius of gyration ($R_{\mathrm{h}} = \RgInf$).

\begin{table}[htbp]
\centering
\caption{Composition of the studied systems at varying number densities for the hedgehog model ($M = 250$, $\kappa=0$) where $\focc$ denotes the approximate volume fraction.}
\label{tab:concentrations}
\begin{tabular}{@{}S[table-format=3.1]S[table-format=2.2]S[table-format=1.2e-1]@{}}
\toprule
{$L$ [$\sigma$]} & {$\focc$ [\unit{\percent}]} & {$M\sigma^3/V$} \\
\midrule
200.0 & 4.97  & 3.13e-5 \\
158.0 & 10.08 & 6.34e-5 \\
138.4 & 14.99 & 9.43e-5 \\
125.6 & 20.06 & 1.26e-4 \\
116.6 & 25.07 & 1.58e-4 \\
\bottomrule
\end{tabular}
\end{table}

The reported results were averaged over 5 independent simulations using different initial configurations and seeds of pseudorandom number generator. In every analysis, the first $34\,\tau$ of each trajectory was omitted to ensure that the system had reached equilibration.

\begin{figure}[htbp]
\centering
\includegraphics{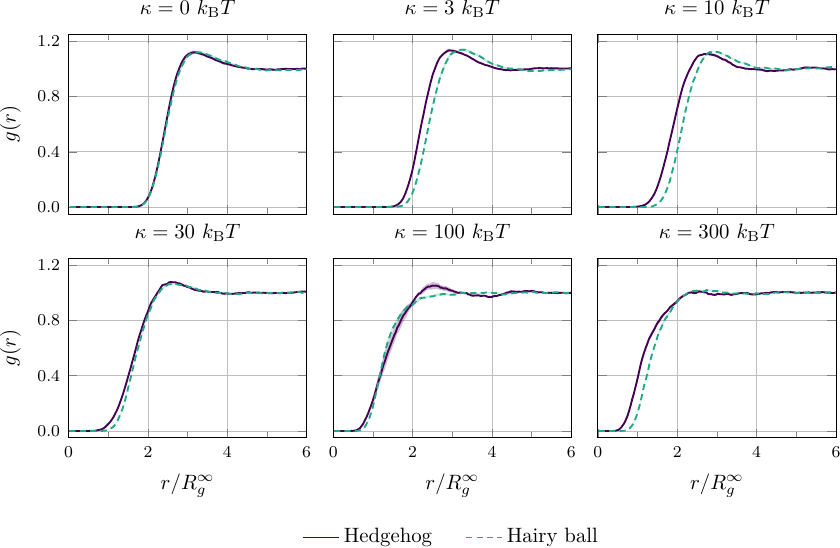}
\caption{Radial distribution function $g(r)$ of the brush centers for the
    hedgehog and hairy ball architectures compared at each bending stiffness, against
    the center distance $r$ in units of the isolated-brush radius of gyration of that
    architecture and stiffness. All configurations have the same number density of
    brushes. Lines are means over five independent runs. Shaded bands show the standard
    errors; at most distances they are narrower than the line width.}
\label{fig:gr-arch-compare}
\end{figure}

\clearpage
\providecommand{\latin}[1]{#1}
\makeatletter
\providecommand{\doi}
  {\begingroup\let\do\@makeother\dospecials
  \catcode`\{=1 \catcode`\}=2 \doi@aux}
\providecommand{\doi@aux}[1]{\endgroup\texttt{#1}}
\makeatother
\providecommand*\mcitethebibliography{\thebibliography}
\csname @ifundefined\endcsname{endmcitethebibliography}
  {\let\endmcitethebibliography\endthebibliography}{}



\begin{mcitethebibliography}{31}
\providecommand*\natexlab[1]{#1}
\providecommand*\mciteSetBstSublistMode[1]{}
\providecommand*\mciteSetBstMaxWidthForm[2]{}
\providecommand*\mciteBstWouldAddEndPuncttrue
  {\def\EndOfBibitem{\unskip.}}
\providecommand*\mciteBstWouldAddEndPunctfalse
  {\let\EndOfBibitem\relax}
\providecommand*\mciteSetBstMidEndSepPunct[3]{}
\providecommand*\mciteSetBstSublistLabelBeginEnd[3]{}
\providecommand*\EndOfBibitem{}
\mciteSetBstSublistMode{f}
\mciteSetBstMaxWidthForm{subitem}{(\alph{mcitesubitemcount})}
\mciteSetBstSublistLabelBeginEnd
  {\mcitemaxwidthsubitemform\space}
  {\relax}
  {\relax}

\bibitem[Vlassopoulos and Cloitre(2014)Vlassopoulos, and
  Cloitre]{vlassopoulos:cocis:2014}
Vlassopoulos,~D.; Cloitre,~M. Tunable rheology of dense soft deformable
  colloids. \emph{Current Opinion in Colloid \& Interface Science}
  \textbf{2014}, \emph{19}, 561--574\relax
\mciteBstWouldAddEndPuncttrue
\mciteSetBstMidEndSepPunct{\mcitedefaultmidpunct}
{\mcitedefaultendpunct}{\mcitedefaultseppunct}\relax
\EndOfBibitem
\bibitem[Likos(2001)]{Likos2001}
Likos,~C.~N. Effective Interactions in Soft Condensed Matter Physics.
  \emph{Phys. Rep.} \textbf{2001}, \emph{348}, 267--439\relax
\mciteBstWouldAddEndPuncttrue
\mciteSetBstMidEndSepPunct{\mcitedefaultmidpunct}
{\mcitedefaultendpunct}{\mcitedefaultseppunct}\relax
\EndOfBibitem
\bibitem[van Hecke(2009)]{vanhecke:jpcm:2009}
van Hecke,~M. Jamming of soft particles: geometry, mechanics, scaling and
  isostaticity. \emph{Journal of Physics: Condensed Matter} \textbf{2009},
  \emph{22}, 033101\relax
\mciteBstWouldAddEndPuncttrue
\mciteSetBstMidEndSepPunct{\mcitedefaultmidpunct}
{\mcitedefaultendpunct}{\mcitedefaultseppunct}\relax
\EndOfBibitem
\bibitem[Vlassopoulos and Cloitre(2021)Vlassopoulos, and
  Cloitre]{Vlassopoulos:Cloitre:2021}
Vlassopoulos,~D.; Cloitre,~M. In \emph{Theory and Applications of Colloidal
  Suspension Rheology}; Wagner,~N.~J., Mewis,~J., Eds.; Cambridge Series in
  Chemical Engineering; Cambridge University Press, 2021; pp 227--290\relax
\mciteBstWouldAddEndPuncttrue
\mciteSetBstMidEndSepPunct{\mcitedefaultmidpunct}
{\mcitedefaultendpunct}{\mcitedefaultseppunct}\relax
\EndOfBibitem
\bibitem[Menut \latin{et~al.}(2012)Menut, Seiffert, Sprakel, and
  Weitz]{menut:sm:2012}
Menut,~P.; Seiffert,~S.; Sprakel,~J.; Weitz,~D.~A. Does size matter? Elasticity
  of compressed suspensions of colloidal- and granular-scale microgels.
  \emph{Soft Matter} \textbf{2012}, \emph{8}, 156--164\relax
\mciteBstWouldAddEndPuncttrue
\mciteSetBstMidEndSepPunct{\mcitedefaultmidpunct}
{\mcitedefaultendpunct}{\mcitedefaultseppunct}\relax
\EndOfBibitem
\bibitem[Pellet and Cloitre(2016)Pellet, and Cloitre]{pellet:sm:2016}
Pellet,~C.; Cloitre,~M. The glass and jamming transitions of soft
  polyelectrolyte microgel suspensions. \emph{Soft Matter} \textbf{2016},
  \emph{12}, 3710--3720\relax
\mciteBstWouldAddEndPuncttrue
\mciteSetBstMidEndSepPunct{\mcitedefaultmidpunct}
{\mcitedefaultendpunct}{\mcitedefaultseppunct}\relax
\EndOfBibitem
\bibitem[Gury \latin{et~al.}(2025)Gury, Gauthier, Suau, Vlassopoulos, and
  Cloitre]{gury:acsnano:2025}
Gury,~L.; Gauthier,~M.; Suau,~J.-M.; Vlassopoulos,~D.; Cloitre,~M. Internal
  Microstructure Dictates Yielding and Flow of Jammed Suspensions and
  Emulsions. \emph{ACS Nano} \textbf{2025}, \emph{19}, 14931--14940\relax
\mciteBstWouldAddEndPuncttrue
\mciteSetBstMidEndSepPunct{\mcitedefaultmidpunct}
{\mcitedefaultendpunct}{\mcitedefaultseppunct}\relax
\EndOfBibitem
\bibitem[Holmqvist \latin{et~al.}(2012)Holmqvist, Mohanty, N{\"a}gele,
  Schurtenberger, and Heinen]{holmqvist:prl:2012}
Holmqvist,~P.; Mohanty,~P.~S.; N{\"a}gele,~G.; Schurtenberger,~P.; Heinen,~M.
  Structure and Dynamics of Loosely Cross-Linked Ionic Microgel Dispersions in
  the Fluid Regime. \emph{Phys. Rev. Lett.} \textbf{2012}, \emph{109},
  048302\relax
\mciteBstWouldAddEndPuncttrue
\mciteSetBstMidEndSepPunct{\mcitedefaultmidpunct}
{\mcitedefaultendpunct}{\mcitedefaultseppunct}\relax
\EndOfBibitem
\bibitem[Conley \latin{et~al.}(2017)Conley, Aebischer, N{\"o}jd,
  Schurtenberger, and Scheffold]{conley:sciadv:2017}
Conley,~G.~M.; Aebischer,~P.; N{\"o}jd,~S.; Schurtenberger,~P.; Scheffold,~F.
  Jamming and overpacking fuzzy microgels: Deformation, interpenetration, and
  compression. \emph{Science Advances} \textbf{2017}, \emph{3}, e1700969\relax
\mciteBstWouldAddEndPuncttrue
\mciteSetBstMidEndSepPunct{\mcitedefaultmidpunct}
{\mcitedefaultendpunct}{\mcitedefaultseppunct}\relax
\EndOfBibitem
\bibitem[Conley \latin{et~al.}(2019)Conley, Zhang, Aebischer, Harden, and
  Scheffold]{conley:natcomm:2019}
Conley,~G.~M.; Zhang,~C.; Aebischer,~P.; Harden,~J.~L.; Scheffold,~F.
  Relationship between rheology and structure of interpenetrating, deforming
  and compressing microgels. \emph{Nature Communications} \textbf{2019},
  \emph{10}, 2436\relax
\mciteBstWouldAddEndPuncttrue
\mciteSetBstMidEndSepPunct{\mcitedefaultmidpunct}
{\mcitedefaultendpunct}{\mcitedefaultseppunct}\relax
\EndOfBibitem
\bibitem[Petrunin \latin{et~al.}(2026)Petrunin, Mathews, H{\"o}fken, Leclercq,
  Schweins, Mota-Santiago, Schneider, Pich, and Scotti]{petrunin:acsnano:2026}
Petrunin,~A.~V.; Mathews,~H.~F.; H{\"o}fken,~T.; Leclercq,~P.; Schweins,~R.;
  Mota-Santiago,~P.; Schneider,~S.; Pich,~A.; Scotti,~A. Compression and
  Interpenetration of Ionic Microgels in Electrostatically Self-Assembled
  Clusters. \emph{ACS Nano} \textbf{2026}, \emph{20}, 21599--21614\relax
\mciteBstWouldAddEndPuncttrue
\mciteSetBstMidEndSepPunct{\mcitedefaultmidpunct}
{\mcitedefaultendpunct}{\mcitedefaultseppunct}\relax
\EndOfBibitem
\bibitem[Bergman \latin{et~al.}(2018)Bergman, Gnan, Obiols-Rabasa, Meijer,
  Rovigatti, Zaccarelli, and Schurtenberger]{bergman:natcomm:2018}
Bergman,~M.~J.; Gnan,~N.; Obiols-Rabasa,~M.; Meijer,~J.-M.; Rovigatti,~L.;
  Zaccarelli,~E.; Schurtenberger,~P. A new look at effective interactions
  between microgel particles. \emph{Nature Communications} \textbf{2018},
  \emph{9}, 5039\relax
\mciteBstWouldAddEndPuncttrue
\mciteSetBstMidEndSepPunct{\mcitedefaultmidpunct}
{\mcitedefaultendpunct}{\mcitedefaultseppunct}\relax
\EndOfBibitem
\bibitem[Rovigatti \latin{et~al.}(2019)Rovigatti, Gnan, Ninarello, and
  Zaccarelli]{rovigatti:mm:2019}
Rovigatti,~L.; Gnan,~N.; Ninarello,~A.; Zaccarelli,~E. Connecting Elasticity
  and Effective Interactions of Neutral Microgels: The Validity of the Hertzian
  Model. \emph{Macromolecules} \textbf{2019}, \emph{52}, 4895--4906\relax
\mciteBstWouldAddEndPuncttrue
\mciteSetBstMidEndSepPunct{\mcitedefaultmidpunct}
{\mcitedefaultendpunct}{\mcitedefaultseppunct}\relax
\EndOfBibitem
\bibitem[Mar{\'\i}n-Aguilar and Zaccarelli(2026)Mar{\'\i}n-Aguilar, and
  Zaccarelli]{marin:pnas:2026}
Mar{\'\i}n-Aguilar,~S.; Zaccarelli,~E. Unexpected behavior of
  ultra-low-crosslinked microgels in crowded conditions. \emph{Proceedings of
  the National Academy of Sciences} \textbf{2026}, \emph{123},
  e2530546123\relax
\mciteBstWouldAddEndPuncttrue
\mciteSetBstMidEndSepPunct{\mcitedefaultmidpunct}
{\mcitedefaultendpunct}{\mcitedefaultseppunct}\relax
\EndOfBibitem
\bibitem[Likos \latin{et~al.}(1998)Likos, L{\"o}wen, Watzlawek, Abbas,
  Jucknischke, Allgaier, and Richter]{Likos1998}
Likos,~C.~N.; L{\"o}wen,~H.; Watzlawek,~M.; Abbas,~B.; Jucknischke,~O.;
  Allgaier,~J.; Richter,~D. Star Polymers Viewed as Ultrasoft Colloidal
  Particles. \emph{Phys. Rev. Lett.} \textbf{1998}, \emph{80}, 4450--4453\relax
\mciteBstWouldAddEndPuncttrue
\mciteSetBstMidEndSepPunct{\mcitedefaultmidpunct}
{\mcitedefaultendpunct}{\mcitedefaultseppunct}\relax
\EndOfBibitem
\bibitem[Witten and Pincus(1986)Witten, and Pincus]{Witten1986}
Witten,~T.~A.; Pincus,~P.~A. Colloid Stabilization by Long Grafted Polymers.
  \emph{Macromolecules} \textbf{1986}, \emph{19}, 2509--2513\relax
\mciteBstWouldAddEndPuncttrue
\mciteSetBstMidEndSepPunct{\mcitedefaultmidpunct}
{\mcitedefaultendpunct}{\mcitedefaultseppunct}\relax
\EndOfBibitem
\bibitem[Mohamed~Yunus \latin{et~al.}(2025)Mohamed~Yunus, G{\"u}rel, Guzik,
  Dieudonn{\'e}-George, Stuart, Likos, Raffa, Truzzolillo, Giuntoli, and
  Parisi]{Yunus2025}
Mohamed~Yunus,~R.~A.; G{\"u}rel,~U.; Guzik,~A.; Dieudonn{\'e}-George,~P.;
  Stuart,~M. C.~A.; Likos,~C.~N.; Raffa,~P.; Truzzolillo,~D.; Giuntoli,~A.;
  Parisi,~D. Glass Transition and Yielding of Ultrasoft Charged Spherical
  Micelles. \emph{Macromolecules} \textbf{2025}, \emph{58}, 9724--9739\relax
\mciteBstWouldAddEndPuncttrue
\mciteSetBstMidEndSepPunct{\mcitedefaultmidpunct}
{\mcitedefaultendpunct}{\mcitedefaultseppunct}\relax
\EndOfBibitem
\bibitem[Doukas \latin{et~al.}(2018)Doukas, Likos, and Ziherl]{doukas:sm:2018}
Doukas,~A.-K.; Likos,~C.~N.; Ziherl,~P. Structure formation in soft
  nanocolloids: liquid-drop model. \emph{Soft Matter} \textbf{2018}, \emph{14},
  3063--3072\relax
\mciteBstWouldAddEndPuncttrue
\mciteSetBstMidEndSepPunct{\mcitedefaultmidpunct}
{\mcitedefaultendpunct}{\mcitedefaultseppunct}\relax
\EndOfBibitem
\bibitem[de~la Cotte \latin{et~al.}(2017)de~la Cotte, Wu, Tr{\'e}visan, Repula,
  and Grelet]{Cotte2017}
de~la Cotte,~A.; Wu,~C.; Tr{\'e}visan,~M.; Repula,~A.; Grelet,~E. Rod-like
  Virus-Based Multiarm Colloidal Molecules. \emph{ACS Nano} \textbf{2017},
  \emph{11}, 10616--10622\relax
\mciteBstWouldAddEndPuncttrue
\mciteSetBstMidEndSepPunct{\mcitedefaultmidpunct}
{\mcitedefaultendpunct}{\mcitedefaultseppunct}\relax
\EndOfBibitem
\bibitem[Zavala-Mart{\'\i}nez and Grelet(2024)Zavala-Mart{\'\i}nez, and
  Grelet]{Zavala2024}
Zavala-Mart{\'\i}nez,~A.~B.; Grelet,~E. M13-Phage-Based Star-Shaped Particles
  with Internal Flexibility. \emph{ACS Nano} \textbf{2024}, \emph{18},
  281--287\relax
\mciteBstWouldAddEndPuncttrue
\mciteSetBstMidEndSepPunct{\mcitedefaultmidpunct}
{\mcitedefaultendpunct}{\mcitedefaultseppunct}\relax
\EndOfBibitem
\bibitem[Jusufi \latin{et~al.}(2001)Jusufi, Likos, and L{\"o}wen]{Jusufi2001}
Jusufi,~A.; Likos,~C.~N.; L{\"o}wen,~H. Conformations and Interactions of
  Star-Branched Polyelectrolytes. \emph{Phys. Rev. Lett.} \textbf{2001},
  \emph{88}, 018301\relax
\mciteBstWouldAddEndPuncttrue
\mciteSetBstMidEndSepPunct{\mcitedefaultmidpunct}
{\mcitedefaultendpunct}{\mcitedefaultseppunct}\relax
\EndOfBibitem
\bibitem[Faller \latin{et~al.}(1999)Faller, Kolb, and
  M{\"u}ller-Plathe]{Faller1999}
Faller,~R.; Kolb,~A.; M{\"u}ller-Plathe,~F. Local Chain Ordering in Amorphous
  Polymer Melts: Influence of Chain Stiffness. \emph{Phys. Chem. Chem. Phys.}
  \textbf{1999}, \emph{1}, 2071--2076\relax
\mciteBstWouldAddEndPuncttrue
\mciteSetBstMidEndSepPunct{\mcitedefaultmidpunct}
{\mcitedefaultendpunct}{\mcitedefaultseppunct}\relax
\EndOfBibitem
\bibitem[Faller and M{\"u}ller-Plathe(2001)Faller, and
  M{\"u}ller-Plathe]{Faller2001}
Faller,~R.; M{\"u}ller-Plathe,~F. Chain Stiffness Intensifies the Reptation
  Characteristics of Polymer Dynamics in the Melt. \emph{ChemPhysChem}
  \textbf{2001}, \emph{2}, 180--184\relax
\mciteBstWouldAddEndPuncttrue
\mciteSetBstMidEndSepPunct{\mcitedefaultmidpunct}
{\mcitedefaultendpunct}{\mcitedefaultseppunct}\relax
\EndOfBibitem
\bibitem[Likos \latin{et~al.}(2001)Likos, Lang, Watzlawek, and
  L{\"o}wen]{Likos2001PRE}
Likos,~C.~N.; Lang,~A.; Watzlawek,~M.; L{\"o}wen,~H. Criterion for Determining
  Clustering versus Reentrant Melting Behavior for Bounded Interaction
  Potentials. \emph{Phys. Rev. E} \textbf{2001}, \emph{63}, 031206\relax
\mciteBstWouldAddEndPuncttrue
\mciteSetBstMidEndSepPunct{\mcitedefaultmidpunct}
{\mcitedefaultendpunct}{\mcitedefaultseppunct}\relax
\EndOfBibitem
\bibitem[Weeks \latin{et~al.}(1971)Weeks, Chandler, and Andersen]{Weeks1971}
Weeks,~J.~D.; Chandler,~D.; Andersen,~H.~C. Role of Repulsive Forces in
  Determining the Equilibrium Structure of Simple Liquids. \emph{J. Chem.
  Phys.} \textbf{1971}, \emph{54}, 5237--5247\relax
\mciteBstWouldAddEndPuncttrue
\mciteSetBstMidEndSepPunct{\mcitedefaultmidpunct}
{\mcitedefaultendpunct}{\mcitedefaultseppunct}\relax
\EndOfBibitem
\bibitem[Warner(1972)]{Warner1972}
Warner,~H.~R. Kinetic Theory and Rheology of Dilute Suspensions of Finitely
  Extendible Dumbbells. \emph{Ind. Eng. Chem. Fundam.} \textbf{1972},
  \emph{11}, 379--387\relax
\mciteBstWouldAddEndPuncttrue
\mciteSetBstMidEndSepPunct{\mcitedefaultmidpunct}
{\mcitedefaultendpunct}{\mcitedefaultseppunct}\relax
\EndOfBibitem
\bibitem[Kremer and Grest(1990)Kremer, and Grest]{Kremer1990}
Kremer,~K.; Grest,~G.~S. Dynamics of Entangled Linear Polymer Melts: A
  Molecular-Dynamics Simulation. \emph{J. Chem. Phys.} \textbf{1990},
  \emph{92}, 5057--5086\relax
\mciteBstWouldAddEndPuncttrue
\mciteSetBstMidEndSepPunct{\mcitedefaultmidpunct}
{\mcitedefaultendpunct}{\mcitedefaultseppunct}\relax
\EndOfBibitem
\bibitem[Grest and Kremer(1990)Grest, and Kremer]{Grest1990}
Grest,~G.~S.; Kremer,~K. Statistical Properties of Random Cross-Linked Rubbers.
  \emph{Macromolecules} \textbf{1990}, \emph{23}, 4994--5000\relax
\mciteBstWouldAddEndPuncttrue
\mciteSetBstMidEndSepPunct{\mcitedefaultmidpunct}
{\mcitedefaultendpunct}{\mcitedefaultseppunct}\relax
\EndOfBibitem
\bibitem[van Gunsteren and Berendsen(1982)van Gunsteren, and
  Berendsen]{Gunsteren1982}
van Gunsteren,~W.~F.; Berendsen,~H. J.~C. Algorithms for Brownian Dynamics.
  \emph{Mol. Phys.} \textbf{1982}, \emph{45}, 637--647\relax
\mciteBstWouldAddEndPuncttrue
\mciteSetBstMidEndSepPunct{\mcitedefaultmidpunct}
{\mcitedefaultendpunct}{\mcitedefaultseppunct}\relax
\EndOfBibitem
\bibitem[Doyle and Underhill(2005)Doyle, and Underhill]{Doyle2005}
Doyle,~P.~S.; Underhill,~P.~T. In \emph{Handbook of Materials Modeling:
  Methods}; Yip,~S., Ed.; Springer: Dordrecht, 2005; pp 2619--2630\relax
\mciteBstWouldAddEndPuncttrue
\mciteSetBstMidEndSepPunct{\mcitedefaultmidpunct}
{\mcitedefaultendpunct}{\mcitedefaultseppunct}\relax
\EndOfBibitem
\end{mcitethebibliography}

\begin{mcitethebibliography}{8}
\providecommand*\natexlab[1]{#1}
\providecommand*\mciteSetBstSublistMode[1]{}
\providecommand*\mciteSetBstMaxWidthForm[2]{}
\providecommand*\mciteBstWouldAddEndPuncttrue
  {\def\EndOfBibitem{\unskip.}}
\providecommand*\mciteBstWouldAddEndPunctfalse
  {\let\EndOfBibitem\relax}
\providecommand*\mciteSetBstMidEndSepPunct[3]{}
\providecommand*\mciteSetBstSublistLabelBeginEnd[3]{}
\providecommand*\EndOfBibitem{}
\mciteSetBstSublistMode{f}
\mciteSetBstMaxWidthForm{subitem}{(\alph{mcitesubitemcount})}
\mciteSetBstSublistLabelBeginEnd
  {\mcitemaxwidthsubitemform\space}
  {\relax}
  {\relax}

\bibitem[Doyle and Underhill(2005)Doyle, and Underhill]{Doyle2005}
Doyle,~P.~S.; Underhill,~P.~T. \emph{Handbook of Materials Modeling: Methods};
  Springer Netherlands: Dordrecht, 2005; pp 2619--2630\relax
\mciteBstWouldAddEndPuncttrue
\mciteSetBstMidEndSepPunct{\mcitedefaultmidpunct}
{\mcitedefaultendpunct}{\mcitedefaultseppunct}\relax
\EndOfBibitem
\bibitem[van Gunsteren and Berendsen(1982)van Gunsteren, and
  Berendsen]{van_Gunsteren20021982}
van Gunsteren,~W.; Berendsen,~H. Algorithms for brownian dynamics.
  \emph{Molecular Physics} \textbf{1982}, \emph{45}, 637--647\relax
\mciteBstWouldAddEndPuncttrue
\mciteSetBstMidEndSepPunct{\mcitedefaultmidpunct}
{\mcitedefaultendpunct}{\mcitedefaultseppunct}\relax
\EndOfBibitem
\bibitem[Schneck \latin{et~al.}(2024)Schneck, Smrek, Likos, and
  Z{\"o}ttl]{schneck2024supercoiled}
Schneck,~C.; Smrek,~J.; Likos,~C.~N.; Z{\"o}ttl,~A. Supercoiled ring polymers
  under shear flow. \emph{Nanoscale} \textbf{2024}, \emph{16}, 8880--8899\relax
\mciteBstWouldAddEndPuncttrue
\mciteSetBstMidEndSepPunct{\mcitedefaultmidpunct}
{\mcitedefaultendpunct}{\mcitedefaultseppunct}\relax
\EndOfBibitem
\bibitem[D{\l}ugosz \latin{et~al.}(2011)D{\l}ugosz, Zieli{\'n}ski, and
  Trylska]{dlugosz_brownian_2011}
D{\l}ugosz,~M.; Zieli{\'n}ski,~P.; Trylska,~J. Brownian Dynamics Simulations on
  {{CPU}} and {{GPU}} with {{BD}}\_{{BOX}}. \emph{J. Comput. Chem.}
  \textbf{2011}, \emph{32}, 2734--2744\relax
\mciteBstWouldAddEndPuncttrue
\mciteSetBstMidEndSepPunct{\mcitedefaultmidpunct}
{\mcitedefaultendpunct}{\mcitedefaultseppunct}\relax
\EndOfBibitem
\bibitem[Ermak and McCammon(1978)Ermak, and McCammon]{ermak_brownian_1978}
Ermak,~D.~L.; McCammon,~J.~A. Brownian Dynamics with Hydrodynamic Interactions.
  \emph{J. Chem. Phys.} \textbf{1978}, \emph{69}, 1352--1360\relax
\mciteBstWouldAddEndPuncttrue
\mciteSetBstMidEndSepPunct{\mcitedefaultmidpunct}
{\mcitedefaultendpunct}{\mcitedefaultseppunct}\relax
\EndOfBibitem
\bibitem[Rotne and Prager(1969)Rotne, and Prager]{rotne_variational_1969}
Rotne,~J.; Prager,~S. Variational {{Treatment}} of {{Hydrodynamic Interaction}}
  in {{Polymers}}. \emph{J. Chem. Phys.} \textbf{1969}, \emph{50},
  4831--4837\relax
\mciteBstWouldAddEndPuncttrue
\mciteSetBstMidEndSepPunct{\mcitedefaultmidpunct}
{\mcitedefaultendpunct}{\mcitedefaultseppunct}\relax
\EndOfBibitem
\bibitem[Yamakawa(1970)]{yamakawa_transport_1970}
Yamakawa,~H. Transport {{Properties}} of {{Polymer Chains}} in {{Dilute
  Solution}}: {{Hydrodynamic Interaction}}. \emph{J. Chem. Phys.}
  \textbf{1970}, \emph{53}, 436--443\relax
\mciteBstWouldAddEndPuncttrue
\mciteSetBstMidEndSepPunct{\mcitedefaultmidpunct}
{\mcitedefaultendpunct}{\mcitedefaultseppunct}\relax
\EndOfBibitem
\end{mcitethebibliography}
\end{document}